# Position Dependent Multilevel Resonances in Restoring Force Profile of a Six-beam $^{87}Rb$ Magneto-Optical Trap

**Abhishek Bhardwaj[1,2], and Aishik Acharya[1*]**

[1] Center for Quantum Engineering, Research and Education (CQuERE), TCG Center for Research and Education in Science and Technology, Kolkata, India

[2] Department of Physics and Center for Atomic, Molecular and Optical Sciences & Technology, Indian Institute of Technology Tirupati, Tirupati, Yerpedu 517619, Andhra Pradesh, India

***E-mail for correspondence:** aishik.acharya@gmail.com

## Abstract

In this manuscript, the dynamics of $^{87}Rb$ atoms in a multilevel magneto-optical trap (MOT) has been investigated. Main focus is on the role of Zeeman sublevels in the laser–atom interaction and the resulting radiation pressure force. Conventional descriptions of MOT operation often rely on simplified one-dimensional models, typically involving a $F_g=0 \rightarrow F_e=1$ transition. These models are useful for understanding the basic cooling and trapping mechanisms, however, these models are insufficient to show the effects of multiple Zeeman sublevels and their associated transitions in realistic atomic systems. In this work, we employ a rate equation approach to calculate the radiation pressure force for the $F_g=2 \rightarrow F_e=3$ transition of $^{87}Rb$ in a six-beam MOT configuration. Additional features in the spatial force profile, which are missing in the conventional simplified one-dimensional model are presented and their physical origin in terms of the contributions from multiple Zeeman transitions have been investigated. Further, conditions under which these additional force peaks emerge and the role of the different beam pairs in the six-beam configuration are explained. Finally, atomic trajectories in the resulting multilevel force landscape have been examined and compared with the dynamics resulting from the simplified force model. This comparison provides insights for the multilevel structure that modifies the restoring dynamics and atomic motion in a realistic magneto-optical trap.

## 1. Introduction

Laser cooling and magneto-optical trapping (MOT) are established techniques for producing cold and spatially confined atomic ensembles, with applications ranging from precision measurements and quantum sensing to studies of ultracold matter [1–4]. In a conventional three-dimensional MOT, three pairs of counter-propagating laser beams provide radiation pressure while an inhomogeneous magnetic field produces position dependent Zeeman shifts. The combined action of the Doppler and Zeeman effects gives rise to velocity dependent damping and spatial confinement of the atoms. The theoretical description of MOT dynamics has traditionally relied on simplified radiation pressure models, in which the atom is approximated as an effective two-level system [4–6]. These models provide a useful framework for understanding the basic cooling and trapping mechanisms and for estimating quantities such as the damping coefficient and restoring force constant. However, real alkali atoms possess multiple ground and excited state Zeeman sublevels, with transition strengths and selection rules determined by their angular-momentum structure. Consequently, the radiation pressure force depends not only on the laser detuning and magnetic field but also on the polarization dependent coupling between individual atomic sublevels. Multilevel treatments have shown that optical pumping and internal state dynamics can substantially modify the light pressure force compared with the two-level description [7,8]. In particular [8], shows evidence that in a Na atom MOT, the magnetic field can mix closely spaced excited state hyperfine levels, changing the spontaneous emission pathways and producing a restoring force.

For an atom possessing multiple Zeeman sublevels, a fixed laser detuning does not correspond to a single optical resonance throughout the trapping region. The magnetic field shifts the energies of the individual ground and excited Zeeman states, causing different optical transitions to become resonant at different spatial positions. However, the appearance and contribution of such resonances to the net MOT force are not determined solely by the atomic level structure. They depend on the polarization, propagation direction, and relative contributions of the other beams forming the complete MOT configuration. In this work, we investigate these effects in a six-beam $^{87}Rb$ MOT using a multilevel rate equation description of the $F_g=2 \rightarrow F_e=3$ $D_2$ transition [9]. We determine the conditions under which additional structures appear in the spatial restoring force profile and distinguish them from features of the velocity-dependent cooling force. By resolving the ground state populations and transition-specific scattering rates, we identify the position dependent resonances responsible for the additional force structures and examine how the complete six-beam configuration influences their manifestation in the force profile. The results provide a more detailed description of the spatial restoring force of a multilevel MOT and establish the conditions required for additional force peaks to occur.

## 2. Theoretical model and methods

### 2.1 MOT configuration and atomic structure

We consider a conventional three-dimensional six-beam magneto-optical trap for $^{87}Rb$ formed by three orthogonal pairs of counter-propagating cooling beams directed along the (x), (y), and (z) axes. The six-beam configuration considered in this work is illustrated schematically in Fig. 1. Each pair consists of oppositely propagating beams with the appropriate circular polarizations, while an anti-Helmholtz coil configuration produces a quadrupole magnetic field whose magnitude increases with displacement from the magnetic field zero. The cooling beams provide velocity dependent radiation pressure through the Doppler shift, whereas the magnetic field introduces position dependent Zeeman shifts that produce the restoring component of the MOT force [5]. This separation between velocity dependent damping and position dependent confinement provides the conventional physical picture of a MOT and forms the basis for the multilevel treatment considered here [10]. The $^{87}Rb$ $D_2$ transition considered in this work connects the ($5S_{1/2}$, $F=2$) ground hyperfine manifold and the ($5P_{3/2}$, $F'=3$) excited hyperfine manifold with a transition wavelength of approximately 780.24 nm.

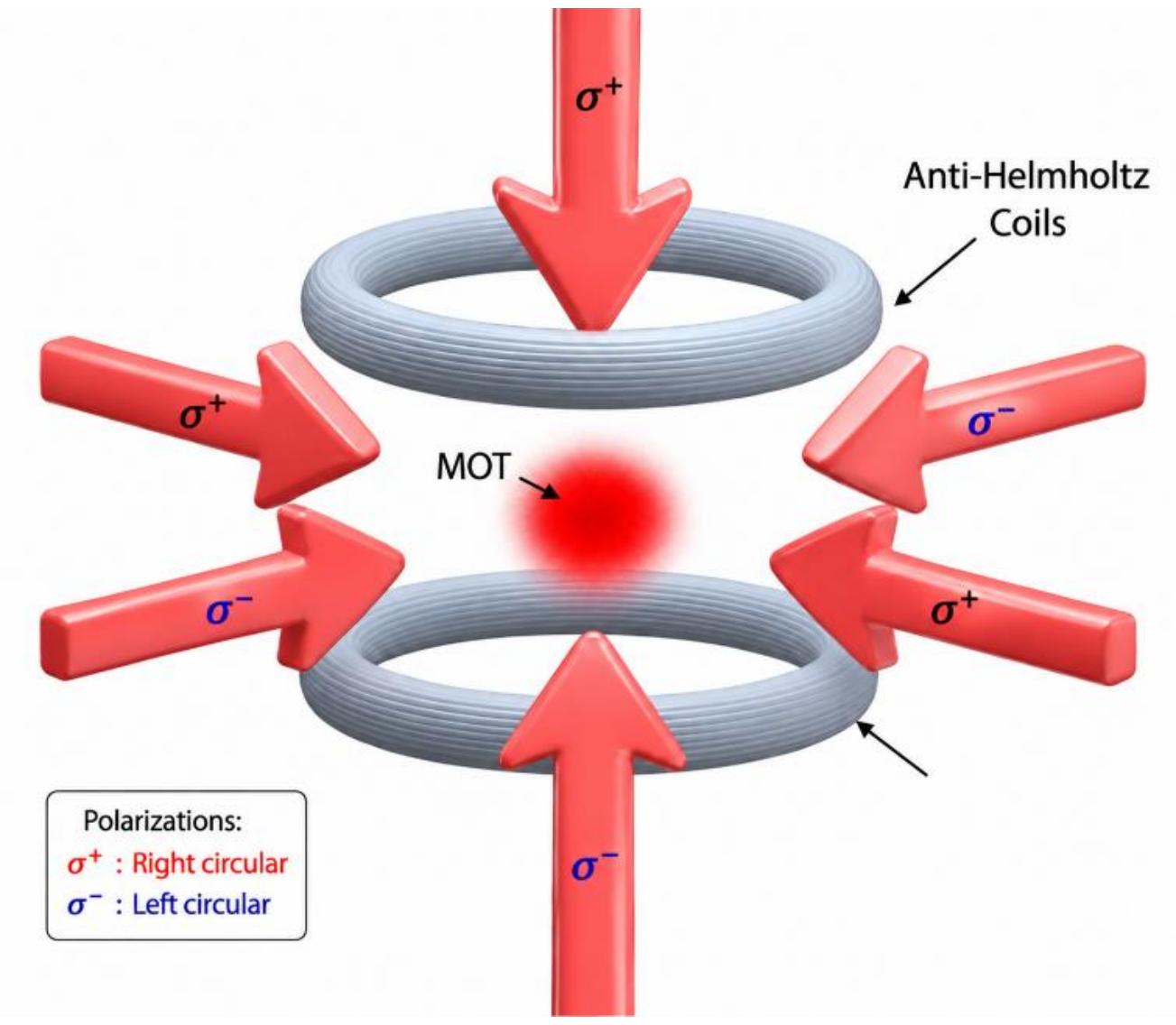

**Figure. 1**. Schematic of the six-beam MOT showing the three pairs of counter-propagating beams, their propagation directions and polarizations, the anti-Helmholtz magnetic field, and the coordinate system.

The ground $5S_{1/2}$ state is split into the (F=1) and (F=2) hyperfine manifolds, while the $5P_{3/2}$ state contains the (F'=0,1,2,3) manifolds. The relevant hyperfine structure of the $D_2$ line and the cooling transition considered in this work are shown in Fig. 2. In a conventional MOT, the cooling light is tuned near the $F_g=2 \rightarrow F_e=3$ transition (here g stands for ground state and e stands for excited state), while a separate repumping field prevents atoms that decay into the F=1 ground manifold from leaving the cooling cycle. In the present work, we restrict the theoretical analysis of the cooling force to the $F_g=2 \rightarrow F_e=3$ transition, since this is the cooling transition responsible for the radiation pressure forces that provide both damping and spatial restoring forces for the trapped $^{87}Rb$ atoms. In the absence of a magnetic field, the Zeeman sublevels belonging to a given hyperfine state are degenerate. The (F=2) ground manifold contains five sublevels, $(m_F = -2, -1, 0, +1, +2,)$, while the (F'=3) excited manifold contains seven sublevels, $(m_F = -3, -2, -1, 0, +1, +2, +3)$.

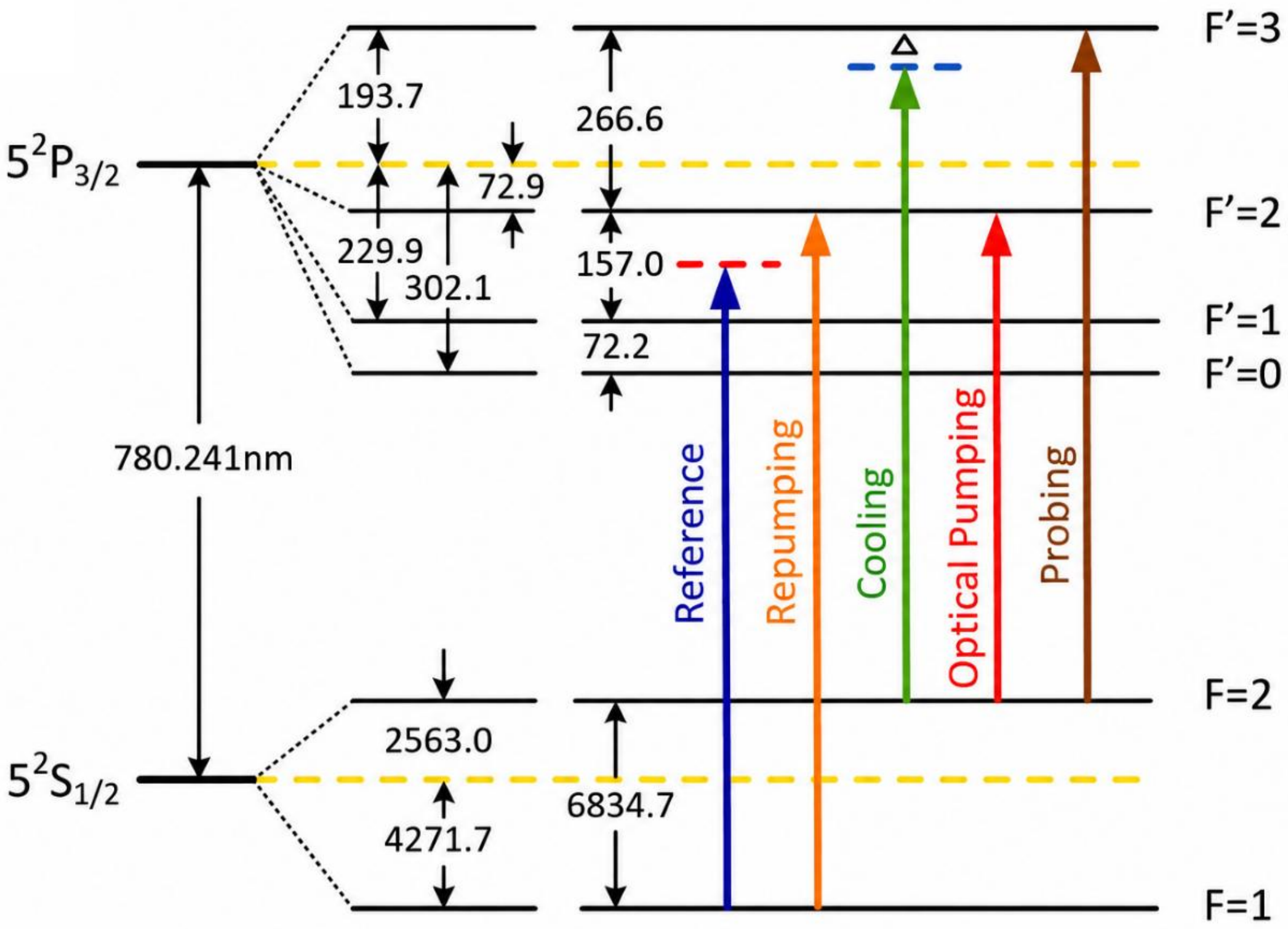

**Figure. 2**. Complete $^{87}Rb$ $D_2$ hyperfine energy level diagram showing the $5S_{1/2}$ and $5P_{3/2}$ manifolds, followed by a clear indication that the $F_g=2 \rightarrow F_e=3$ transition is the cooling transition considered in this work.

An applied magnetic field removes this degeneracy, producing a position dependent energy shift of the individual sublevels. In the weak-field regime relevant to the MOT, the shift of a particular hyperfine Zeeman state is approximately proportional to its Landé (g)-factor) ( $g_F$), magnetic quantum number ($m_F$), and local magnetic field magnitude at position vector **r** ($B(\mathbf{r})$) as described by eq.1, where $\mu_B$ is the Bohr magneton [11,12].

$$\Delta E(r) = g_F m_F \mu_B B(\mathbf{r}) \tag{1}$$

The important distinction between a simplified two-level description and the actual $^{87}Rb$ system in uniform magnetic field gradient is illustrated in Fig. 3. The energy and magnetic field axes are shown in arbitrary units for visualization of the relative Zeeman level splitting. In a simple MOT model, the ground and excited states are often represented as $F_g=0 \rightarrow F_e=1$ energy levels whose resonance is shifted as the atom moves through the magnetic field. The real $F_g=2 \rightarrow F_e=3$ transition, however, consists of multiple ground and excited state Zeeman sublevels connected by polarization dependent transitions. The relative strengths of these transitions are determined by the angular momentum coupling coefficients, while the allowed transitions are governed by the polarization dependent selection rules. Consequently, the laser does not interact with a single transition whose resonance shifts uniformly with position; rather, several transitions with different Zeeman shifts and transition strengths can contribute to the total scattering force.

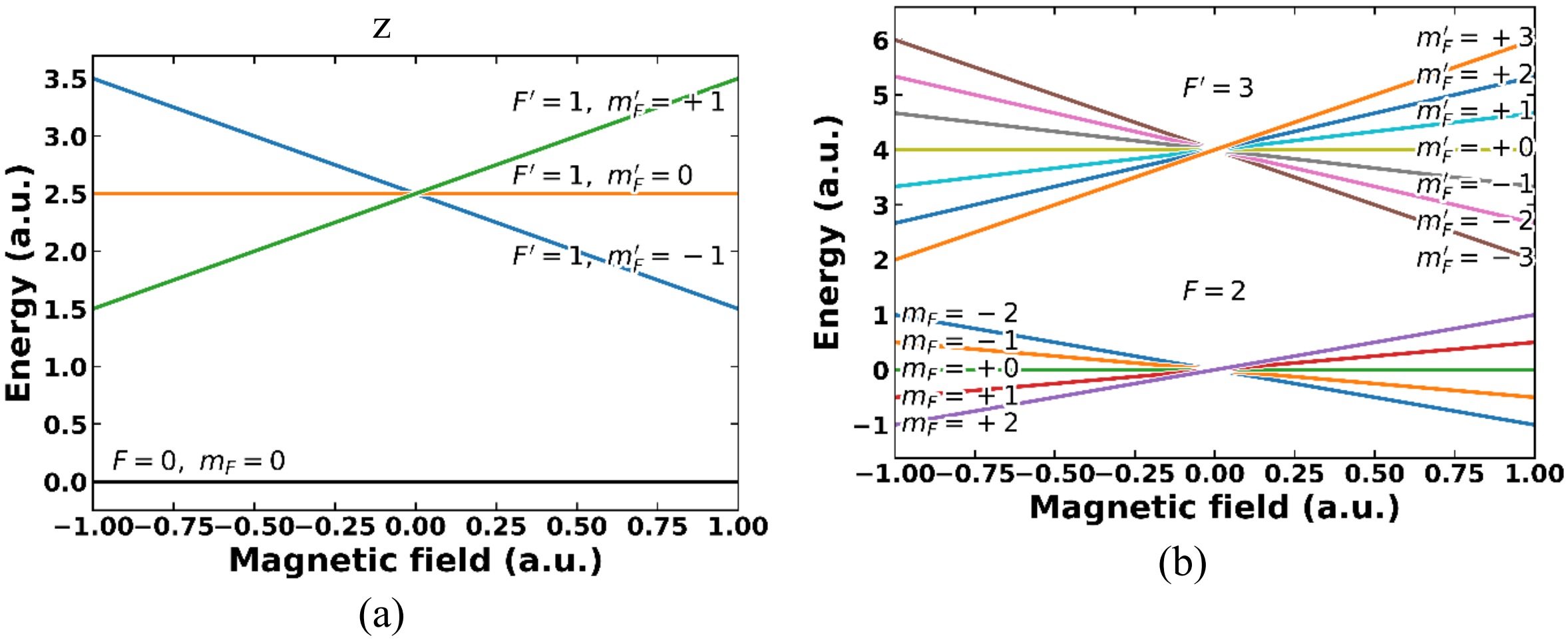

**Figure. 3**. Side-by-side comparison of (a) a simplified two-level Zeeman model $F_g=0 \rightarrow F_e=1$ and (b) $^{87}Rb$ $F_g=2 \rightarrow F_e=3$ energy level diagram in quadrupole magnetic field.

The six-beam geometry is crucial because each atom simultaneously interacts with radiation propagating along three orthogonal directions, with the corresponding polarization components contributing to optical pumping and radiation pressure. Previous rate equation studies of MOTs with non-trivial level structures have likewise shown that the laser geometry and internal state dynamics can strongly influence the resulting trapping forces and populations [11].

## 2.2 Population dynamics and radiation pressure force

The atomic population dynamics are described using a rate-equation model that accounts for laser induced transitions and spontaneous decay among the five ground and seven excited Zeeman sublevels. The population vector N evolves according to

$$\frac{dN}{dt} = M(r,v)\, N \tag{2}$$

where M is the population evolution matrix, incorporating optical pumping and spontaneous emission, while r and v denote atomic position and velocity, respectively. At each position and velocity, the steady state populations are obtained from

$$M(r,v)\, N_{ss}=0,\ \sum_i N_{ss,i}=1 \tag{3}$$

The transition rate induced by laser beam b between ground state i and excited state j, is calculated as

$$R_{ij}^{b}=\frac{\Gamma_{s_b}}{2}\frac{\left|D_{ij}^{b}\right|^2}{1+\frac{4}{\Gamma^2}-\left[\left(E_{e,j}+E_{g,i}\right)+\delta_b-k_b.v\right]^2}$$

**(4)**

Here, $\Gamma$ is the natural linewidth, $s_b$ is the beam intensity parameter, $D_{ij}^{b}$ is the polarization projected dipole coupling, $E_{e,j}$and $E_{g,i}$ are the dressed excited- and ground-state energies, $\delta_b$ is the laser detuning, and $k_b$ is the beam wavevector. $D_{ij}^{b}$ includes the dipole matrix element between the dressed states and the projection of the laser polarization onto the local magnetic-field quantization basis. The steady state solution is obtained numerically using singular value decomposition (SVD). The steady state populations are evaluated locally for each position and velocity, assuming that the internal state dynamics reach equilibrium on a timescale short compared with the atomic centre of mass motion. The radiation pressure force is then calculated by summing the momentum transfer from all laser beams:

$$F_{laser}=\hbar\sum_{b}k_b\sum_{i,j}R_{ij}^{(b)}\left(N_{g,i}-N_{e,j}\right)$$

**(5)**

where $\hbar$ is the reduced Planck constant, and $N_{g,i}$and $N_{e,j}$ are the ground and excited state populations. The population difference accounts for absorption and stimulated emission.

The force calculation used in this work accounts for these multilevel processes through a rate equation description. For each position and velocity, the model determines the populations of the relevant internal states and the scattering rates associated with the allowed transitions driven by the six cooling beams. In this study, the wave vector $k=2\pi/\lambda$ ($\lambda$ is the wavelength of laser beam) and natural linewidth $\Gamma$ are used as the characteristic inverse-length and inverse-time scales, respectively. Accordingly, position is expressed in units of $k^{-1}$, velocity in units of $\Gamma/k$, time in units of $\Gamma^{-1}$, and force in units of $\hbar k\Gamma$. Laser detuning and magnetic field related frequencies are normalized to $\Gamma$. The saturation parameter s (given by $s=I/I_0$, where $I_0$ is saturation intensity of light and I is the intensity of incident beam) and internal state populations are dimensionless. The atomic mass is expressed in the corresponding scaled mass($\bar{m}$) units given by $\bar{m} = m\Gamma/\hbar k^2$, in the rate equation calculation where m is the physical atomic mass of $^{87}Rb$. We define a dimensionless parameter $\alpha$ to characterize the magnetic field gradient as $\alpha=\mu_B B'/\hbar\Gamma$, where $B'$ is the axial magnetic field gradient and $\mu_B$ is the Bohr magneton. For the calculation we use $\alpha=1$. Unless otherwise stated, all quantities shown in the subsequent figures are given in these scaled units.

## 3. Results and discussion

The multilevel model described in Sec. 2 reveals additional structure in the spatial restoring force of the six-beam $^{87}Rb$ MOT. In contrast to the velocity dependent force, where no corresponding additional extrema are observed, the restoring force profiles along the three spatial axes exhibit distinct additional maxima. We investigate this behaviour by comparing the spatial and velocity dependent forces, examining the redistribution of populations among the ground state Zeeman sublevels, and resolving the position dependent scattering rates of the individual optical transitions. These results establish the connection between Zeeman shifts, population mixing, spatial resonances, and the observed restoring force structure. All force profiles presented in this work are evaluated along one coordinate at a time, with the remaining spatial coordinates and velocity components set to zero. In particular, the position dependent profiles are calculated at zero atomic velocity $v=0$, while the velocity dependent profiles are evaluated at the trap centre $x=y=z=0$.

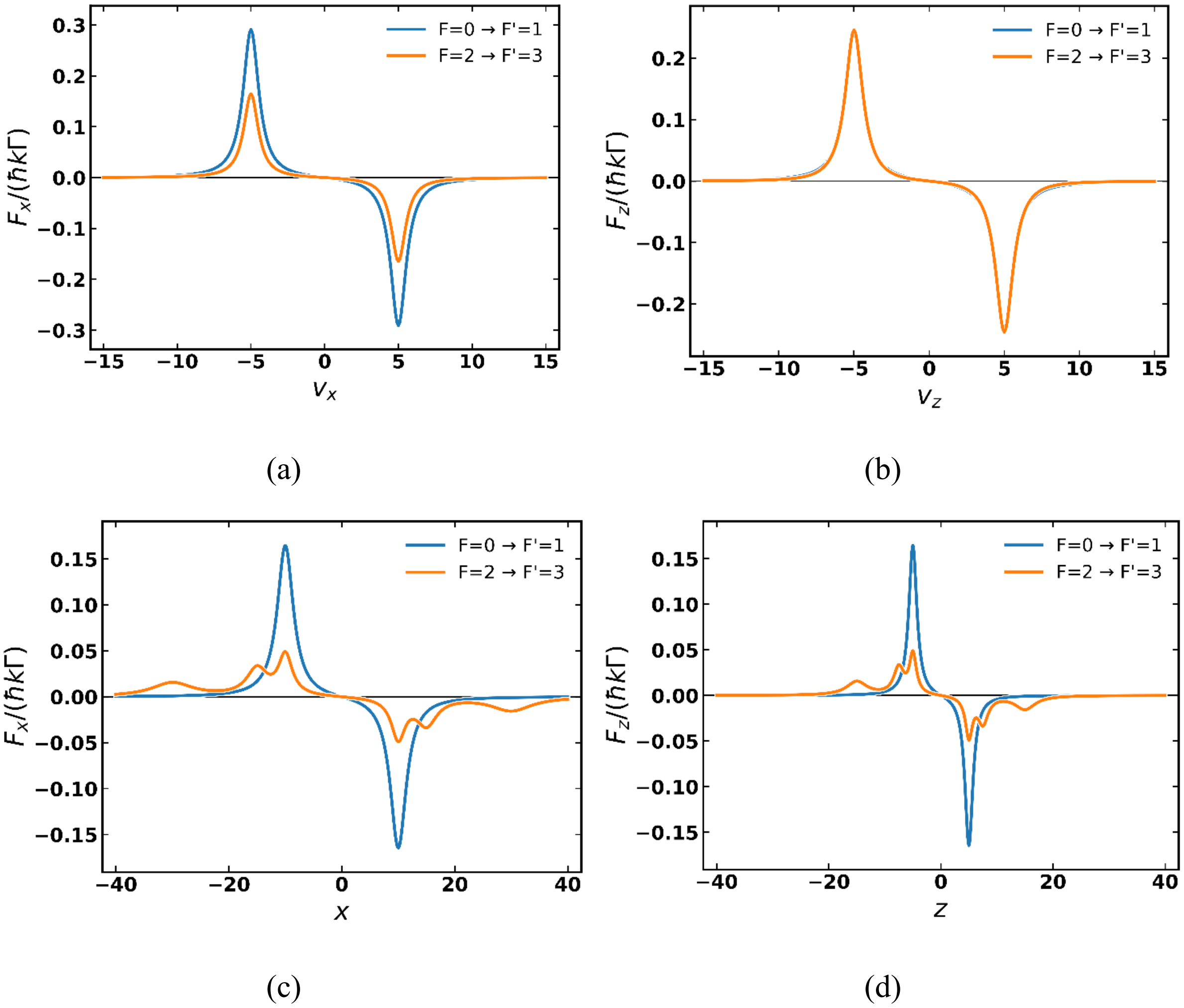

**Figure 4.** Comparison of velocity and position dependent radiation pressure forces for the $F_g=0 \rightarrow F_e=1$ and $F_g=2 \rightarrow F_e=3$ transitions in the six-beam MOT. **(a)** as a function of atomic velocity $v_x$. **(b)** as a function of atomic velocity $v_z$, showing the damping force profiles for the two transitions. **(c)** as a function of position x. **(d)** as a function of position z, showing additional spatial structures in the restoring force profiles for the multilevel transition that are not present in the corresponding velocity dependent force profiles. Refer to Sec. 2 for the unit system.

### 3.1 Spatial restoring force in the six-beam MOT

We first calculate the radiation pressure force along x and z axes while varying the corresponding atomic position around the trap center. Due to cylindrical symmetry of quadrupole magnetic field x and y axes force profile are similar. The resulting restoring force profiles exhibit the expected restoring behaviour near the magnetic field zero. However, in the multilevel calculation, additional local maxima and minima appear in the spatial force profiles away from the trap center as shown in Fig. 4(c) and Fig. 4(d). These structures are observed along the different spatial directions of the six-beam MOT and are not reproduced in the corresponding simplified description. The force is also evaluated as a function of the atomic velocity along each of the three axes. In contrast to the spatial profiles, the velocity dependent force curves do not exhibit corresponding additional peaks as depicted in Fig. 4(a) and Fig. 4(b). The velocity profiles retain the overall cooling force behaviour, with the force opposing the atomic motion over the relevant velocity range. We also found that the additional peaks are absent in 1D $^{87}Rb$ MOT for $F_g=2 \rightarrow F_e=3$ transition and appear in the force profile only if the corresponding orthogonal pair of beams are present as shown in Fig. 5. This clearly points to influence of orthogonal beams in the formation of additional force profile peaks.

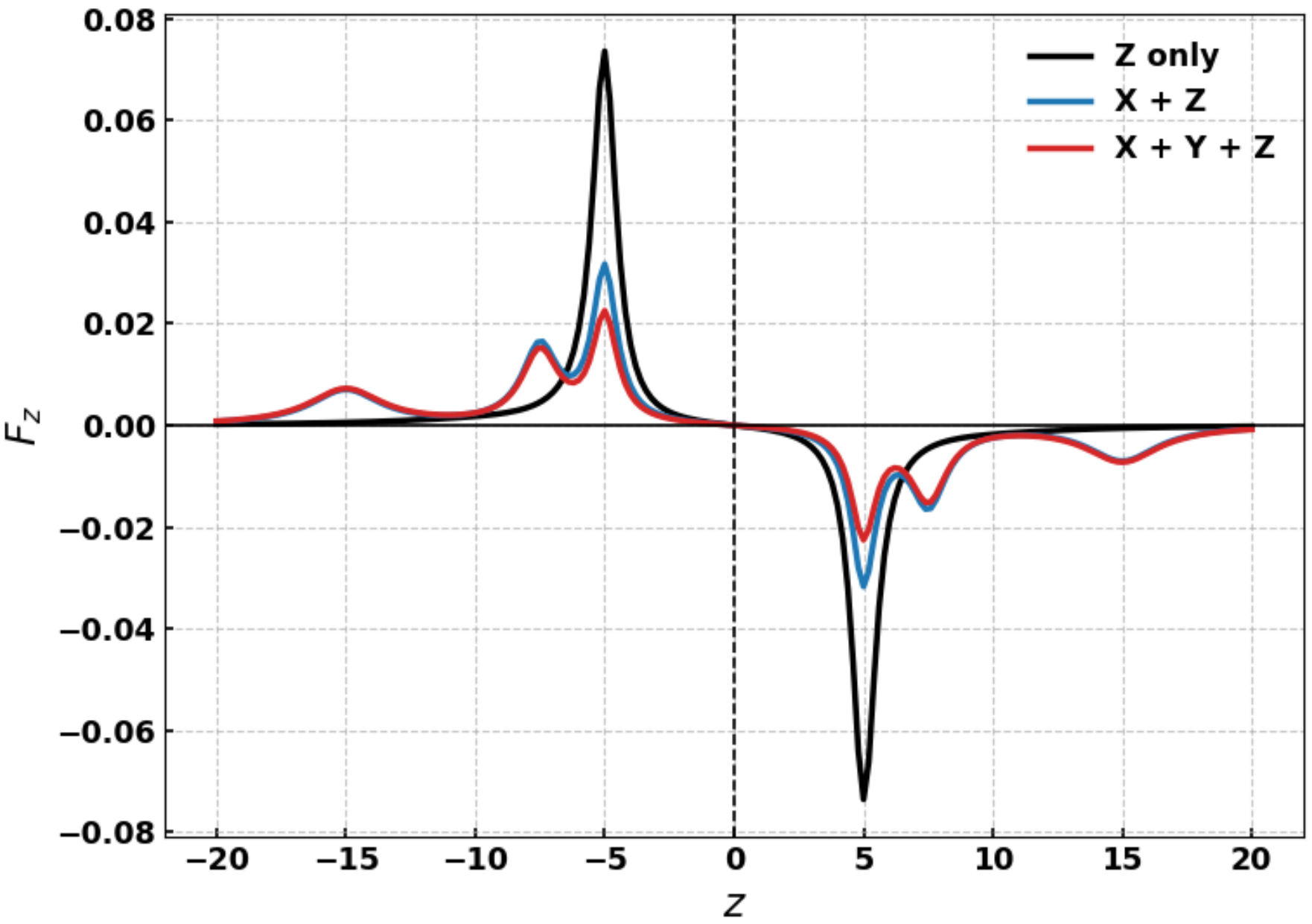

**Figure 5**. Axial restoring force (z axis) for $^{87}Rb$ $F_g=2 \rightarrow F_e=3$ transition with different beam configurations: - only , ±z axis, (±x, ±z) axes, and (±x, ±y, ±z) axes, showing the emergence of additional force peaks with addition of orthogonal beams.

## 3.2 Population mixing and position dependent atomic resonances

To investigate the influence of orthogonal beams on the origin of additional restoring force peaks, we examine the populations of the ground state Zeeman sublevels as the atom moves through the MOT. First, we consider the simple two-level system $F_g=0 \rightarrow F_e=1$. The ground state is $F_g=0$ which has only $m_F=0$ Zeeman sublevel as shown in Fig. 6(a). So, we see dips in population corresponding to the force profile peaks as shown in Fig. 4(a). Similarly for a similar two-beam configuration in $F_g=2 \rightarrow F_e=3$ we see similar population distribution because the circularly polarised light will pump the atom into a cyclic transition in extreme states as shown in Fig. 6(b). However, when one pair of orthogonal beams are added to the system along x axis, the five sublevels of the ($F_g=2$) state have comparable population levels throughout the trapping region due to the population redistribution as shown in Fig. 6(c). This results in appearance of additional force profile peaks visible in the blue curve of Fig 6. As the atom moves through the magnetic field, the transition frequencies shift, while optical pumping continuously modifies the populations from which those transitions can be driven. Finally, if we add all three pair of MOT beams along the three orthogonal axes, we get uniform mixing in all $m_F$ ground state Zeeman sublevels as seen in Fig. 6(d). The spatial force therefore depends on two coupled effects: the position dependent resonance condition and the distribution of atomic population among the Zeeman states. This coupling is absent from a simple two-level description in which the internal state is represented by a single effective transition due to optical pumping in extreme state for the $F_g=0 \rightarrow F_e=1$ transition.

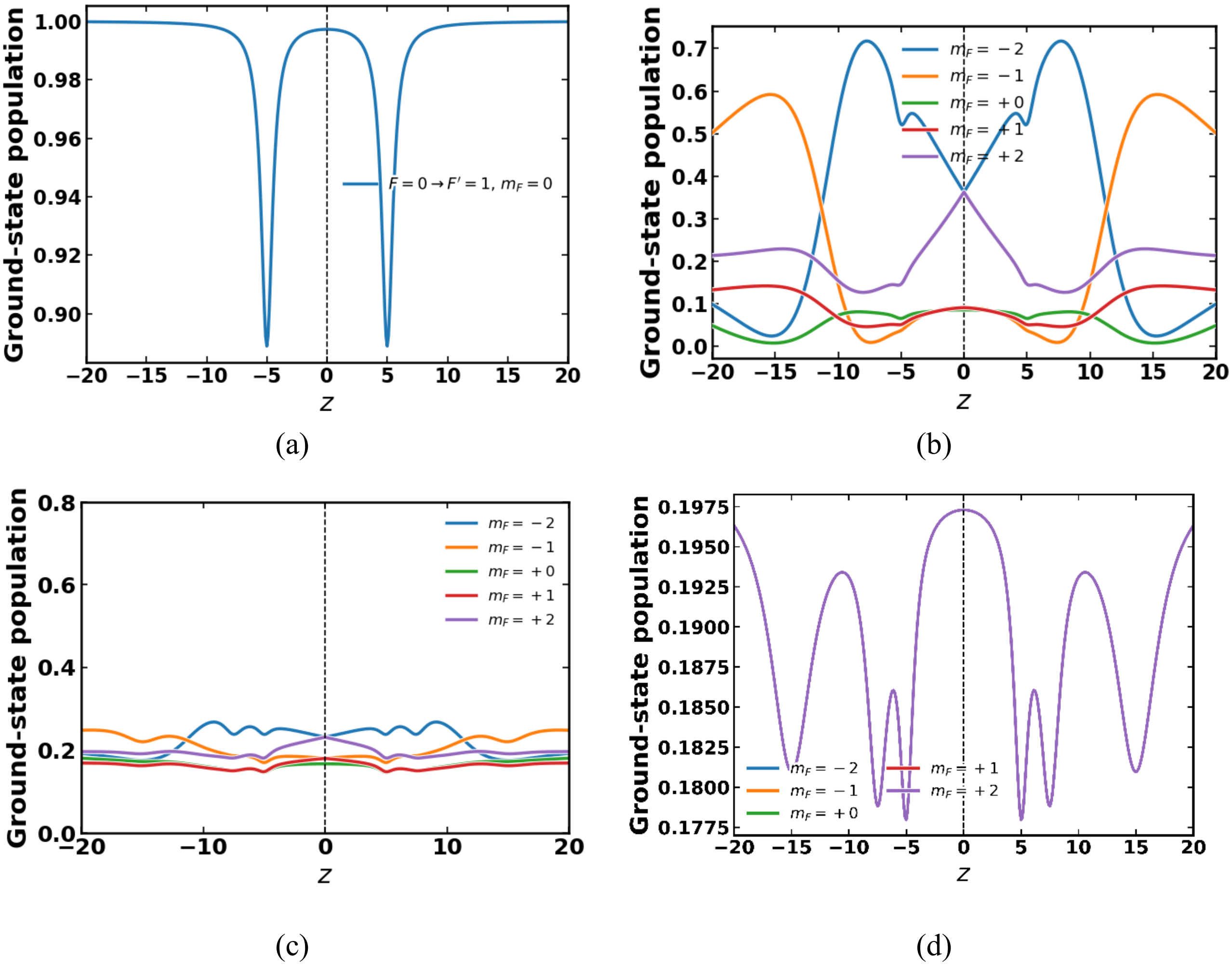

**Figure 6**. **(a)** Ground state population of the F=0 manifold for the $F_g=0 \rightarrow F_e=1$ transition for in case of axial beams (±z) only. **(b)** Ground state populations of the five Zeeman sublevels of F=2 for the $F_g=2 \rightarrow F_e=3$ transition for ±x and ±z beams. **(c)** Ground state populations of the five Zeeman sublevels of F=2 for the $F_g=2 \rightarrow F_e=3$ transition for ±x and ±z beams. The population distribution is nearly uniform. **(d)** Ground state populations of the five Zeeman sublevels of F=2 for the $F_g=2 \rightarrow F_e=3$ transition for ±x, ±y (radial beams) and ±z beams. The ground state population is now same for all $m_F$ sublevels.

### 3.3 Position dependent scattering resonances and origin of the restoring force peaks

The spatial variation of the atomic populations alone does not give the exact position of the additional force peaks. The spatial variation of atomic populations alone does not fully explain the additional extrema observed in the restoring force profile. To identify their origin, the position dependent scattering rates of the individual Zeeman transitions are calculated using the effective detuning, which incorporates the laser detuning, Doppler shift and position dependent Zeeman shifts. For the PyLCP rate equation model, the transition rate is given by Eq. (4), with the transition coupling determined by the polarization-projected dipole matrix element.

As atoms move through the quadrupole magnetic field, the energies of the excited state Zeeman sublevels vary with position. Consequently, different optical transitions satisfy the resonance condition at different spatial locations. This produces enhanced scattering at specific positions, as illustrated in Fig. 8 for the relevant transitions under circularly polarized illumination.

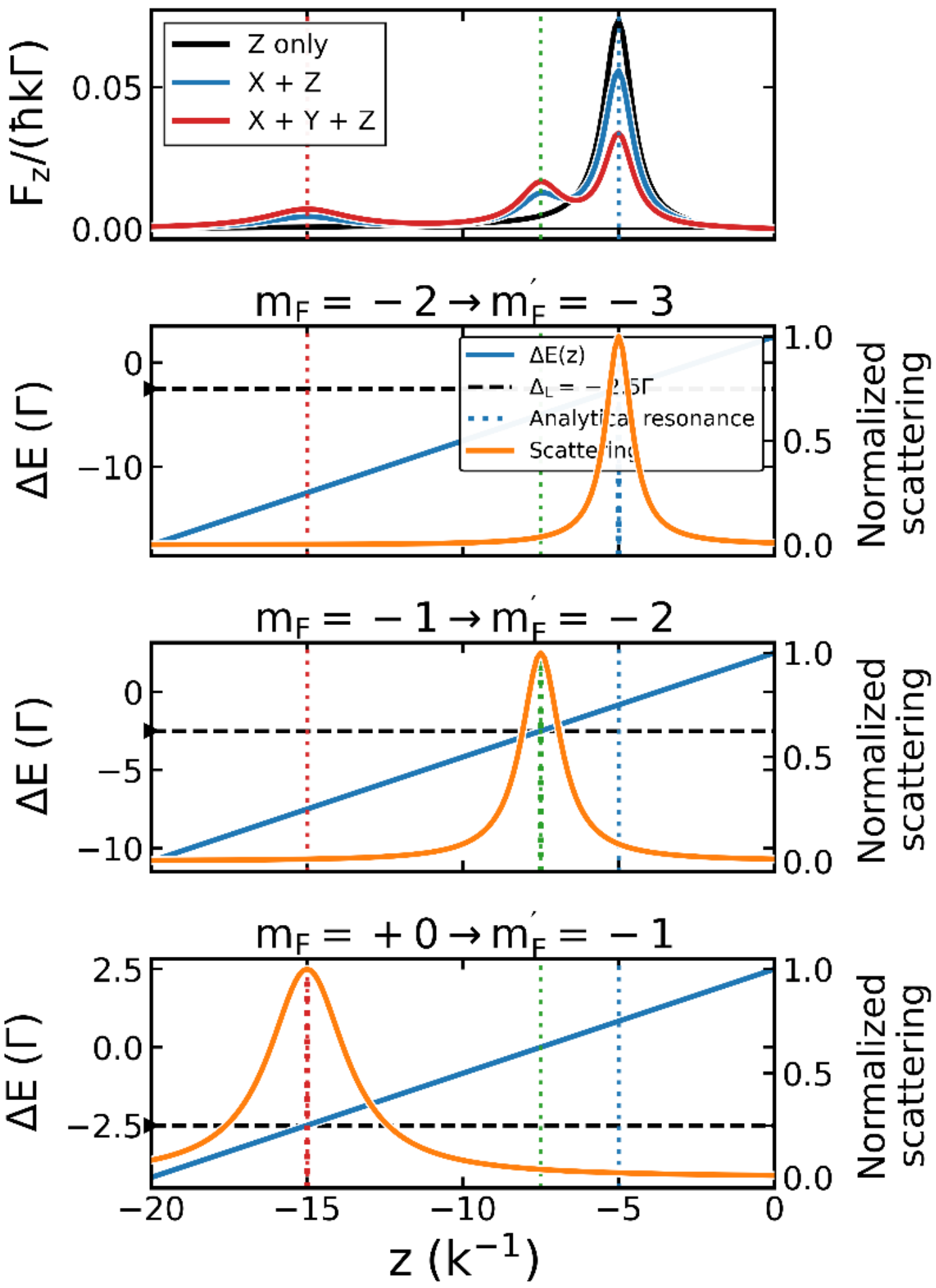

**Figure. 7**. Position dependent scattering rates in $F_g=2 \rightarrow F_e=3$ transitions for the relevant ($m_F \rightarrow m_{F'}$) transitions for a fixed laser detuning (-2.5 Γ), with the positions of the corresponding resonances identified for atoms due to circularly polarised laser beams.

To establish the connection between these resonances and the restoring-force structures, the positions of the calculated scattering rate maxima are compared with those of the force maxima. For the effective model with $g_{Fg}$ =0 and $g_{Fe}$ =1/3, laser detuning -2.5 Γ, saturation parameter s=1, three prominent force maxima occur at z = -5.018, -7.455 and -14.971. The corresponding maxima in the axial net scattering rate profile occur at z = -5.017, -7.455 and -14.976, respectively. The corresponding scattering rate maxima agree with the force peak positions to within 0.034%. The calculated scattering profiles and the pronounced maxima at specific spatial positions as illustrated in Fig. 7. The spatial correspondence between the enhanced scattering and the restoring force extrema demonstrates that the additional force structures originate from position dependent resonances of the multilevel atomic system. As different Zeeman transitions become resonant at different positions, their scattering contributions are selectively enhanced. At the same time, optical pumping redistributes the population among the ground state sublevels, modifying the strength of the available transitions. The resulting force is therefore determined by the coupled evolution of the atomic internal state and the local resonance condition.

The scattering rates provide a physical explanation for why the additional structures are prominent in the spatial restoring force but are not reproduced as additional peaks in the velocity dependent force. The results therefore demonstrate that the restoring force of a multilevel six-beam MOT originates from the internal state dynamics of the atom and the spatially varying resonance conditions imposed by the magnetic field.

## 3.4 Capture velocity and escape velocity analysis

To compare the trapping performance of the $F_g=0 \rightarrow F_e=1$ and $F_g=2 \rightarrow F_e=3$ MOT configurations, we examine their capture velocities in conjunction with the corresponding spatial force profiles [15]. As shown in Fig. 8(a) and Fig. 8(b), the $F_g=2 \rightarrow F_e=3$ configuration exhibits a higher capture velocity ($v_{cap}=9.98\ \Gamma/k$) than the $F_g=0 \rightarrow F_e=1$ configuration ($v_{cap}=9.29\ \Gamma/k$), despite having a lower peak braking force. This behaviour can be attributed to the broader spatial region over which the decelerating force acts. The extended braking region allows atoms approaching the MOT centre to dissipate more kinetic energy before reaching the trapping region, thereby increasing the range of initial velocities for which capture is possible. This comparison also highlights the limitations of interpreting the Doppler temperature limit solely through a simplified two-level description. The standard Doppler limit for $^{87}Rb$ approximately 146 μK is derived from an idealised two-level model [16] and does not fully account for the multiple Zeeman sublevels and optical transitions involved in the $F_g=2 \rightarrow F_e=3$ transition, as illustrated in Fig. 4(b). Consequently, the temperature observed in a six-beam MOT cannot be understood from the two-level Doppler limit alone. The multilevel structure and associated optical pumping dynamics must also be considered when interpreting the cooling behaviour.

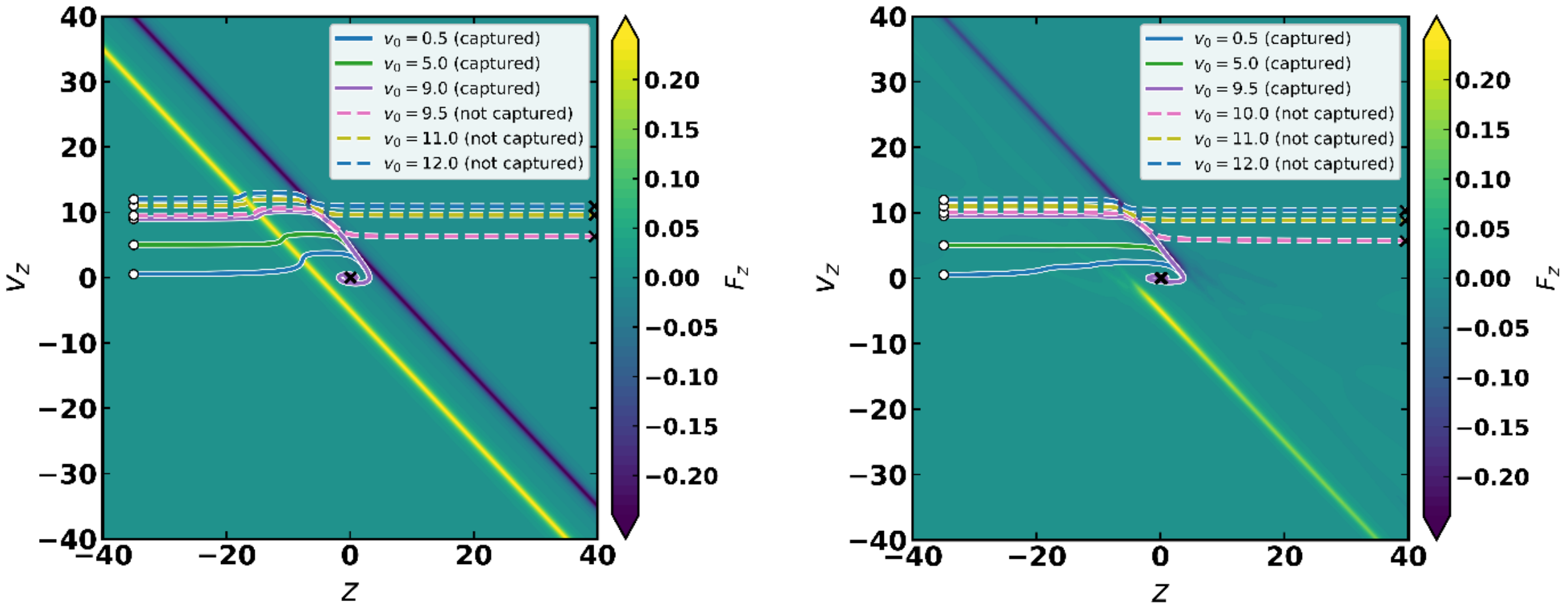

(a) (b)

**Figure 8**. Phase-space trajectories of atoms with different initial velocities superimposed on the axial radiation pressure force map ($F_z(z,vz)$) for (a) the six-beam $F_g=0 \rightarrow F_e=1$ system and (b) the two-beam $F_g=2 \rightarrow F_e=3$ system. Solid and dashed curves represent captured and non-captured trajectories, respectively. Refer to Sec.2 for unit system.

A complementary comparison of the two configurations is obtained by evaluating the outward escape velocity of an atom within the force profile region as a function of position. At each position, the escape velocity is defined as the maximum initial outward velocity for which an atom can still be returned towards the trapping region by the MOT force. The resulting spatial dependence is shown in Fig. 9. At the MOT centre, the two configurations exhibit comparable escape velocities. However, away from the centre, the escape velocity decreases more rapidly for the $F_g=0 \rightarrow F_e=1$ configuration than for the $F_g=2 \rightarrow F_e=3$ configuration. This indicates that the six-beam $F_g=2 \rightarrow F_e=3$ MOT can resist outward atomic motion over a wider spatial region, consistent with the extended braking region identified in the capture velocity analysis. Taken together, the capture and escape velocity results demonstrate the importance of the spatial extent of the restoring and decelerating forces, rather than their peak magnitude alone, in determining the trapping performance of the two configurations.

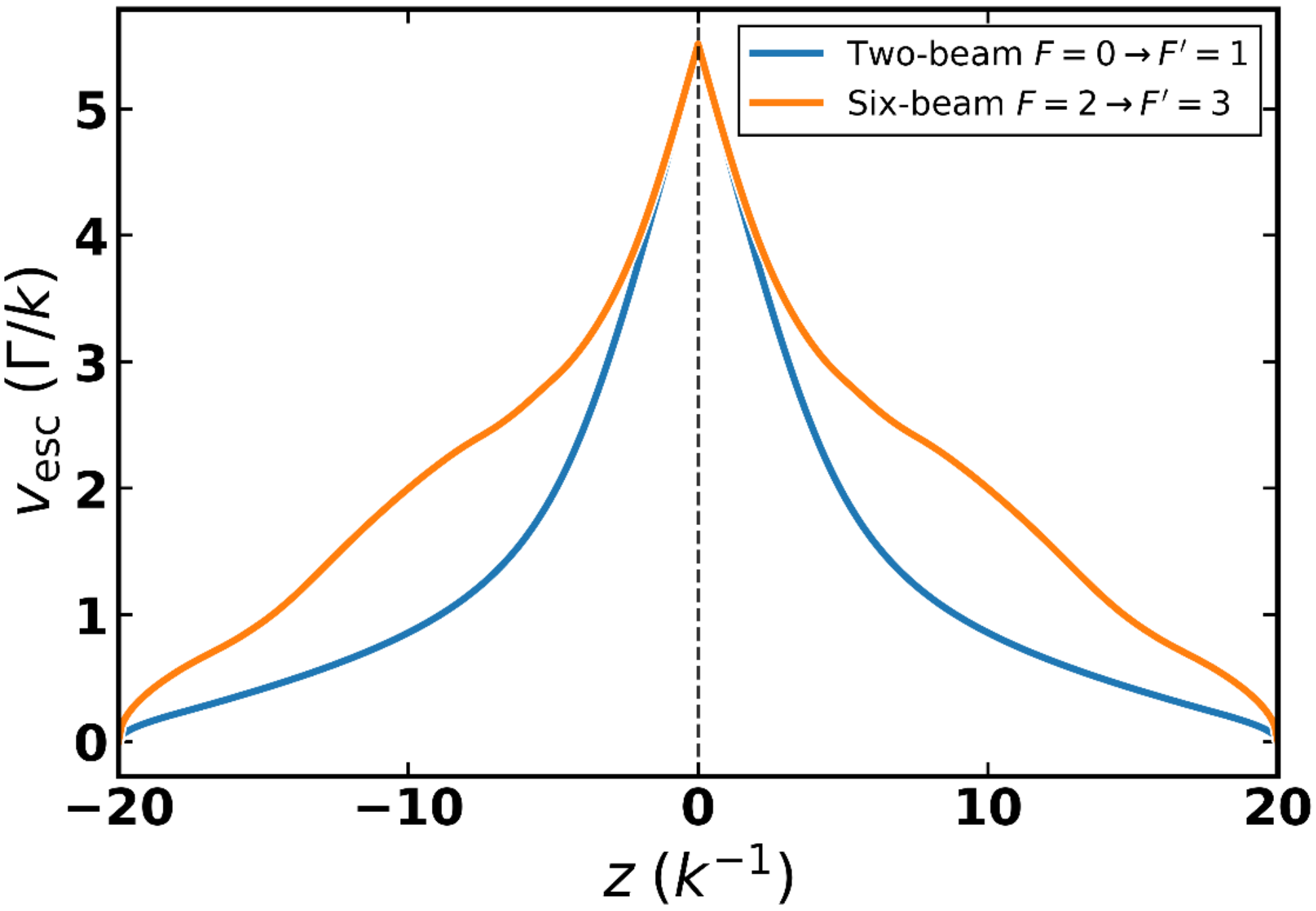

**Figure 9.** Comparison of the outward escape velocity ($v_{esc}$ as a function of position (z) for the two-beam $F_g=0 \rightarrow F_e=1$ and six-beam $F_g=2 \rightarrow F_e=3$ MOT configurations.

## 4. Conclusion

In this work, we investigated the radiation pressure force in a multilevel $^{87}Rb$ magneto-optical trap (MOT) using the $F_g=2 \rightarrow F_e=3$ transition and compared its behaviour with the simplified $F_g=0 \rightarrow F_e=1$ model. In contrast to the conventional description of the MOT restoring force, the multilevel calculation reveals additional structures in the spatial restoring force profiles along the trapping axes. These features are observed in the position dependent force but are absent from the velocity dependent force profiles. The results indicate that these structures originate from the position dependence of the atomic transition frequencies in the magnetic field gradient. As the atom moves through the MOT, Zeeman shifts modify the resonance conditions of individual transitions, allowing specific transitions to become resonant at distinct spatial positions and produce enhanced photon scattering and corresponding features in the restoring force. The calculated ground state populations further provide insight into the role of internal state dynamics and optical pumping in determining the spatial force response. We further investigated the consequences of these force structures for atomic motion by analysing phase space trajectories, capture velocities and spatially dependent escape velocities. The $F_g=2 \rightarrow F_e=3$ configuration exhibits a higher capture velocity of 9.98 $\Gamma/k$, compared with 9.29 $\Gamma/k$ for the simplified $F_g=0 \rightarrow F_e=1$ configuration, despite exhibiting a lower peak braking force. This apparent difference arises from the broader spatial region over which the decelerating force acts, allowing atoms to dissipate more kinetic energy before reaching the trapping region. The escape velocity analysis further shows that, although the two configurations exhibit comparable escape velocities near the MOT centre, the escape velocity decreases more rapidly away from the centre for the simplified configuration. In contrast, the multilevel configuration maintains a stronger resistance to outward atomic motion over a wider spatial region.

These results demonstrate that the trapping performance of a MOT cannot be assessed solely from the peak magnitude of its restoring force or a local restoring force coefficient. Instead, the spatial extent and structure of the force profile play an important role in determining atomic capture and confinement. In particular, the additional position dependent resonances arising from the multilevel Zeeman structure can modify atomic trajectories and influence the capture and escape characteristics of the trap. This work highlights the importance of accounting for internal state structure, optical pumping and polarization dependent transitions when describing the dynamics of realistic multilevel MOTs.